\pdfoutput=1
\documentclass[reprint,amsmath,amssymb,aps,prx,floatfix,superscriptaddress,nofootinbib,longbibliography]{revtex4-2}

\usepackage{colortbl}
\usepackage{graphicx}
\usepackage{makecell}
\usepackage{mathtools}
\usepackage{multirow}
\usepackage{booktabs}
\usepackage{xcolor}
\definecolor{darkblue}{rgb}{0.0,0.0,0.55}
\definecolor{reddish}{rgb}{0.65,0.10,0.10}
\usepackage[colorlinks=true,citecolor=darkblue,linkcolor=reddish,urlcolor=darkblue]{hyperref}

\begin{document}

\title{Agentic program search for primordial black hole models in single-field inflation}

\author{Ze-Yu Peng}
\email{pengzeyu23@mails.ucas.ac.cn}
\affiliation{School of Physical Sciences, University of Chinese Academy of Sciences, Beijing 100049, China}
\affiliation{International Centre for Theoretical Physics Asia-Pacific, University of Chinese Academy of Sciences, Beijing 100190, China}
\affiliation{Taiji Laboratory for Gravitational Wave Universe, University of Chinese Academy of Sciences, Beijing 100049, China}

\author{Qing-Yu Lan}
\email{lanqingyu19@mails.ucas.ac.cn}
\affiliation{School of Physical Sciences, University of Chinese Academy of Sciences, Beijing 100049, China}

\author{Zhan-He Wang}
\email{wangzhanhe19@mails.ucas.ac.cn}
\affiliation{School of Physical Sciences, University of Chinese Academy of Sciences, Beijing 100049, China}

\author{Gen Ye}
\email{yegen@ucas.ac.cn}
\affiliation{School of Physical Sciences, University of Chinese Academy of Sciences, Beijing 100049, China}

\author{Jun Zhang}
\email{zhangjun@ucas.ac.cn}
\affiliation{International Centre for Theoretical Physics Asia-Pacific, University of Chinese Academy of Sciences, Beijing 100190, China}
\affiliation{Taiji Laboratory for Gravitational Wave Universe, University of Chinese Academy of Sciences, Beijing 100049, China}

\author{Yun-Song Piao}
\email{yspiao@ucas.ac.cn}
\affiliation{School of Physical Sciences, University of Chinese Academy of Sciences, Beijing 100049, China}
\affiliation{International Centre for Theoretical Physics Asia-Pacific, University of Chinese Academy of Sciences, Beijing 100190, China}
\affiliation{School of Fundamental Physics and Mathematical Sciences, Hangzhou Institute for Advanced Study, University of Chinese Academy of Sciences, Hangzhou 310024, China}
\affiliation{Institute of Theoretical Physics, Chinese Academy of Sciences, Beijing 100190, China}

\begin{abstract}
A single-field model of inflation responsible for primordial black
hole (PBH) dark matter while remaining consistent with the cosmic
microwave background (CMB) is difficult to construct.
In this paper, we automate this construction with
AgenticEvolve (\href{https://arxiv.org/abs/2610.31326}{arXiv:2610.31326}), our evolutionary program search
framework driven by large language model (LLM) agents.
Each run consists of several parallel searches, called islands,
and on each island an agent carries out the search in a persistent session.
The agents can propose models from their knowledge of published
models and revise them through numerical experiments that they
design and run themselves. Here, we extend AgenticEvolve so that
a task can provide a computational interface for the agents'
analysis scripts. In our task, the interface is the numerical
solver used by the evaluator, and the solver computes the
inflationary background, the power spectrum of curvature
perturbations and the mass function of PBHs. The agents found
dozens of potentials that generate asteroid-mass PBH dark matter
under both the Planck and Atacama Cosmology Telescope (ACT) DR6
constraints on the spectral index $n_s$ at CMB scales. We discuss
the implications of our results.
\end{abstract}

\maketitle

\section{Introduction}

Primordial black holes (PBHs) in the asteroid-mass range can make
up all of the dark
matter~\cite{carr2020,green2021,carr2021,montero2019,gorton2024}.
They form when large curvature perturbations generated during
inflation re-enter the
horizon~\cite{zeldovich1967,hawking1971,carr1974,carr1993,ivanov1994,garciabellido1996,sasaki2018,ozsoy2023},
which requires the curvature power spectrum to rise by about seven
orders of magnitude from cosmic microwave background (CMB) scales
to the much smaller PBH scales~\cite{motohashi2017}. In
single-field inflation, this enhancement arises when the inflaton
crosses a region where the slope of the potential nearly vanishes,
such as a near-stationary inflection
point~\cite{garciabellido2017,germani2017,ezquiaga2017,kannike2017,ballesteros2017}.
The inflaton then decelerates in a phase of ultra-slow
roll~\cite{kinney2005,dimopoulos2017}.

A potential that generates this enhancement while remaining
consistent with CMB observations is difficult to construct.
Inflection-point models, for example, typically predict a scalar
spectral index $n_s$ below the Planck
value~\cite{planck2018,germani2017,ezquiaga2017,allegrini2025}, and the higher
value of $n_s$ favored by the Atacama Cosmology Telescope (ACT)
DR6~\cite{act2025} exacerbates this
tension~\cite{frolovsky2025,allegrini2026,wang2026}. Moreover, the PBH abundance
is exponentially sensitive to the peak amplitude of the power
spectrum, so the parameters of the potential must be
fine-tuned~\cite{cole2023}, see existing potentials
\cite{garciabellido2017,hertzberg2018,ballesteros2017} and
\cite{Cai:2023uhc}. The new ACT value of $n_s$ has already
required new constructions~\cite{peng2025,wang2026}.

Symbolic regression~\cite{sousa2024} and genetic
algorithms~\cite{abel2023,kamerkar2023} have been used to find
potentials consistent with CMB observations.
DeepInflation~\cite{peng2026} combines a large language model
(LLM) agent~\cite{yao2023} with symbolic regression to search for
inflationary potentials. Symbolic regression and genetic
algorithms have also been used to reconstruct the expansion
history of the
Universe~\cite{bogdanos2009,arjona2020,bartlett2024,sousaneto2025} and
the oscillations in the primordial power
spectrum~\cite{peng2026b}.

In LLM-driven evolutionary program search, the LLM proposes
modifications to candidate programs based on its knowledge, and an
evaluator scores the resulting programs.
FunSearch~\cite{romeraparedes2024} improved on the best-known
constructions in extremal combinatorics, and
AlphaEvolve~\cite{novikov2025} developed algorithms that surpass
the state of the art on a range of problems in mathematics and
computer science. We recently presented
AgenticEvolve~\cite{agenticevolve},\footnote{\url{https://github.com/pengzy-cosmo/AgenticEvolve}}
in which an LLM agent carries out the search in a persistent
session and can design and run experiments between evaluations to
guide its revisions to the candidate program.

In this work, we use AgenticEvolve to search for single-field
inflationary potentials that generate asteroid-mass PBH dark
matter while satisfying CMB constraints. For this task, we
extended the framework so that the agents can call the numerical
solver used by the evaluator in their experiments. The agents
found potentials that meet all targets for both the Planck and ACT
ranges of $n_s$. They adapted constructions known from the
literature through numerical experiments, and some of the
resulting potentials extend published models.
We use representative cases to show how the
agents diagnosed unsuccessful candidates and revised their
constructions.

The rest of this paper is organized as follows.
Section~\ref{sec:agenticevolve} describes the AgenticEvolve
framework, and Sec.~\ref{sec:task} defines the PBH search task and
evaluation pipeline. Section~\ref{sec:results} presents the search
results and examines four representative potentials. We discuss
our findings and conclude in Sec.~\ref{sec:discussion}.

\section{AgenticEvolve}\label{sec:agenticevolve}

\begin{figure*}[t]
\centering
\includegraphics[width=0.9\textwidth]{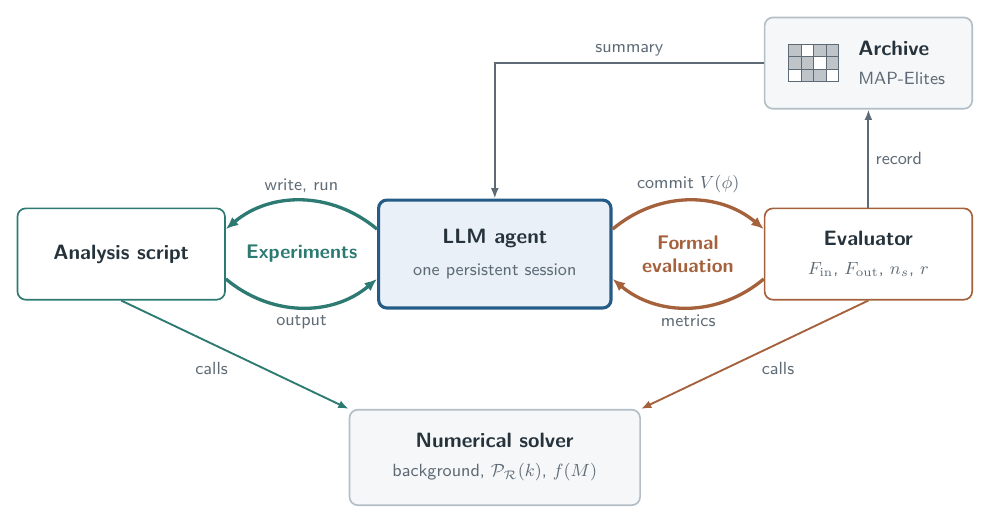}
\caption{One island of AgenticEvolve. The agent runs experiments with analysis scripts and commits the candidate program for formal evaluation. The analysis scripts can call the numerical solver used by the evaluator. Each committed program is recorded in the archive, and after each commit the agent receives a summary of the island's MAP-Elites grid.}
\label{fig:architecture}
\end{figure*}

We perform the search with AgenticEvolve~\cite{agenticevolve}, an
evolutionary program search framework driven by LLM agents. Each
run consists of several parallel searches, called islands. On each
island, one agent carries out the search in a persistent session
(Fig.~\ref{fig:architecture}). The agent conducts experiments by
writing and executing analysis scripts, uses their output to
revise the candidate program, and commits it for formal
evaluation. The evaluator computes the candidate's metrics and
returns them to the agent. Because the session lasts for the
entire run, the agent can draw on earlier experiments and
evaluations when deciding how to revise the program.

For this work, we extended AgenticEvolve so that a task can
provide a computational interface for the agent's analysis
scripts. In our task, the interface is the numerical solver used
by the evaluator. The solver computes the inflationary background,
the curvature power spectrum and the PBH mass function
(Sec.~\ref{sec:task}). Before each commit, the agent can therefore
compute these quantities for trial potentials and scan their
parameters.

Every committed program is stored in an archive. Each island also
maintains a MAP-Elites grid~\cite{mapelites} that groups evaluated
programs by features computed by the evaluator. Each cell covers a
range of feature values and retains the highest-fitness program
within that range. The grid thus preserves candidates with
different features alongside the best program. After each commit,
the agent receives a summary of the grid and can retrieve any
archived program for further modification. In this work, the
islands do not exchange programs.

\section{PBH search task}\label{sec:task}

We search for single-field inflationary potentials that produce
PBHs making up a substantial fraction of the dark matter and that
agree with CMB observations. A candidate program defines the
potential $V(\phi;a)$ of a canonical, minimally coupled scalar
field in reduced Planck units and the initial field value
$\phi_0$. The overall normalization of $V$ is free, and the
evaluator determines $a$ from the PBH abundance.

\subsection{Targets}\label{sec:targets}

We describe the PBHs by their mass function $f(M)$, the fraction of the dark matter in PBHs per unit $\ln M$ today. We target the mass range $10^{-14}\,M_\odot \le M \le 10^{-10}\,M_\odot$, in which current observations allow PBHs to constitute all of the dark matter~\cite{carr2021,smyth2020}. The fractions of the dark matter in PBHs with masses inside and outside this range are
\begin{equation}
\begin{aligned}
    F_\mathrm{in} &= \int_{10^{-14}M_\odot}^{10^{-10}M_\odot} f(M)\,d\ln M, \\
    F_\mathrm{out} &= \int f(M)\,d\ln M - F_\mathrm{in}.
\end{aligned}
\label{eq:Fin}
\end{equation}
A candidate meets the targets when
\begin{equation}
\begin{aligned}
    0.1 \le F_\mathrm{in} &\le 1, & F_\mathrm{out} &\le F_\mathrm{in}/9, \\
    0.955 \le n_s &\le 0.975, & r &\le 0.036,
\end{aligned}
\label{eq:targets}
\end{equation}
where the spectral index $n_s$ and the tensor-to-scalar ratio $r$ are evaluated at the pivot scale $k_* = 0.05\,\mathrm{Mpc}^{-1}$. The second condition requires at least $90\%$ of the total PBH abundance to lie in this mass range. The range of $n_s$ extends about $2.4\sigma$ around the Planck 2018 value~\cite{planck2018}, and the bound on $r$ is taken from BICEP/Keck~\cite{bicepkeck2021}. In one run, we instead require $0.971 \le n_s \le 0.977$, the $1\sigma$ range obtained by combining ACT DR6 and Planck with CMB lensing and baryon acoustic oscillations~\cite{act2025}. To meet these targets, the curvature power spectrum $\mathcal{P}_\mathcal{R}(k)$ must rise from $2.1\times10^{-9}$ at CMB scales to values of order $10^{-2}$ at the scales corresponding to PBHs in this mass range.

\subsection{Evaluation}\label{sec:evaluation}

Starting at $\phi_0$ with the slow-roll velocity, the evaluator integrates the background equations of motion until inflation ends at $\epsilon=1$. Here $\epsilon \equiv -d\ln H/dN$, and $N$ is the number of e-folds. The pivot scale $k_*$ leaves the horizon $N_* = 60$ e-folds before the end of inflation. For potentials that produce PBHs, $\epsilon$ decreases rapidly over an interval of inflation, so that $\eta \equiv d\ln\epsilon/dN$ becomes strongly negative and slow roll is violated~\cite{motohashi2017}. The evaluator therefore integrates the Mukhanov--Sasaki equation~\cite{sasaki1986,mukhanov1988} for every scalar mode from Bunch--Davies initial conditions to the end of inflation. It also solves the corresponding tensor equation at $k_*$. The overall normalization of $V$ is fixed by $\mathcal{P}_\mathcal{R}(k_*) = A_s = 2.1\times10^{-9}$, and $n_s$ and $r$ are obtained from the computed spectra at $k_*$.

PBHs form when large curvature perturbations re-enter the horizon during radiation domination. We follow Refs.~\cite{gow2021,cole2025} and apply the Press--Schechter method to the compaction function, assuming Gaussian curvature perturbations. The horizon mass at re-entry of a mode with wavenumber $k$ is $M_H(k) = M_\mathrm{eq}(k_\mathrm{eq}/k)^2$, with $M_\mathrm{eq} = 2.8\times10^{17}\,M_\odot$ and $k_\mathrm{eq} = 0.0102\,\mathrm{Mpc}^{-1}$. The linear compaction $g$, smoothed on the scale $R = 1/k$, has variance
\begin{equation}
    \sigma^2(R) = \frac{16}{81}\int d\ln k'\,(k'R)^4\,W^2(k'R)\,\mathcal{P}_\mathcal{R}(k'),
    \label{eq:sigma}
\end{equation}
where $W(x) = 3(\sin x - x\cos x)/x^3$ is the top-hat window, set to zero beyond its first zero at $x = 4.49$. A region collapses when its compaction $C = g - 3g^2/8$ exceeds $C_c = 0.55$, which corresponds to $g > g_c = 0.77$. We include only perturbations with $g \le 4/3$, for which $C$ increases with $g$. The PBH mass follows the critical-collapse relation~\cite{koike1995,niemeyer1998}
\begin{equation}
    M = K M_H\,(g - g_c)^\gamma, \qquad K = 4, \quad \gamma = 0.36.
    \label{eq:critical}
\end{equation}
The present-day mass function is
\begin{equation}
\begin{aligned}
    f(M) &= \frac{1}{\Omega_\mathrm{CDM}}\int d\ln M_H \left(\frac{M_\mathrm{eq}}{M_H}\right)^{1/2} \frac{M}{M_H}\,\frac{\mu^{1/\gamma}}{\gamma}\,P(g), \\
    \mu &= \frac{M}{K M_H},
\end{aligned}
\label{eq:fM}
\end{equation}
where $g = g_c + \mu^{1/\gamma}$ follows from Eq.~\eqref{eq:critical}, $P(g)$ is the Gaussian probability density with variance $\sigma^2$ on the corresponding scale, and $\Omega_\mathrm{CDM} = 0.26$. The factor $(M_\mathrm{eq}/M_H)^{1/2}$ accounts for the growth of the PBH energy density relative to radiation until matter--radiation equality. The PBH abundance depends on the collapse criterion and the perturbation statistics, as discussed in Sec.~\ref{sec:discussion}.

\subsection{Calibration}\label{sec:calibration}

The abundance depends exponentially on the amplitude of $\mathcal{P}_\mathcal{R}$ at PBH scales through the Gaussian tail of $P(g)$ in Eq.~\eqref{eq:fM}. $F_\mathrm{in}$ is extremely sensitive to the parameters that set this amplitude. The evaluator therefore determines one parameter of the potential, $a$, from the abundance by solving $\log_{10}F_\mathrm{in} = -0.5$ within an interval specified by the candidate. The agent selects the form of the potential, chooses which parameter to calibrate, and specifies the remaining parameter values. The calibration fixes only $F_\mathrm{in}$, and the evaluator checks $F_\mathrm{out}$, $n_s$ and $r$ at the calibrated value of $a$.

The values reported in Sec.~\ref{sec:results} are recomputed with finer grids and tighter tolerances than those used during the search, and $a$ is recalibrated. Appendix~\ref{app:task} gives both sets of numerical settings and the resulting changes.

\subsection{Search setup}\label{sec:setup}

The initial program defines $V = \phi^2 + a\phi^4$. The task description tells the agent that plateau potentials with a bump, dip or step near the field values where the PBH scales leave the horizon are known solutions~\cite{atal2019,mishra2020,kefala2021,inomata2021,cai2022}. It encourages the agent to explore potentials whose overall shape or theoretically motivated terms produce the enhancement. No specific potential or literature reference is provided, and the agent has no internet access. The task provides the evaluator's solver as the computational interface described in Sec.~\ref{sec:agenticevolve}. The agent can read this code and call it from its analysis scripts. We describe the task setup in more detail in Appendix~\ref{app:task}.

The fitness of a candidate measures how far $F_\mathrm{in}$,
$F_\mathrm{out}$, $n_s$ and $r$ lie outside their target ranges.
It is zero for every candidate that meets all targets, so it does
not rank successful candidates. We consider two features for the
MAP-Elites grid to retain successful candidates with different
background dynamics and peak shapes. The first is the minimum of
$\eta$ between horizon exit of the pivot scale and the end of
inflation, which measures how sharply $\epsilon$ decreases. The
second is the width in $\ln k$ of the peak of
$\mathcal{P}_\mathcal{R}$ at one tenth of its maximum.

We report three runs with GPT-6.1-sol. In the Planck run, we use
the Planck range of $n_s$ and the default reasoning effort. We
also repeat the Planck search with the xhigh reasoning effort in
the Planck-xhigh run. In the ACT run, we use the default reasoning
effort and the $1\sigma$ range of $n_s$ from ACT DR6, which is
more difficult to accommodate in models that generate
PBHs~\cite{wang2026}. Each run consists of three islands. On each
island, the agent can make at most 15 commits and run analysis
scripts at most 20 times before each commit.

\section{Results}\label{sec:results}

\subsection{Overview}\label{sec:overview}

In the Planck, Planck-xhigh and ACT runs, the agents found a total
of 64 potentials that meet all targets (Table~\ref{tab:runs}).
Each run took a few hours and cost a few US dollars in LLM API
calls.\footnote{We estimate the cost based on the standard API
prices of GPT-6.1-sol, which are 2~USD per million input tokens,
0.10~USD per million cached input tokens and 10~USD per million
output tokens.}

\begin{table*}[t]
\caption{The three runs. Each run made 45 commits, 15 on each of its three islands. The last two columns give the wall-clock time of the run and the estimated cost of its LLM API calls.}
\label{tab:runs}
\centering
\renewcommand{\arraystretch}{1.2}
\setlength{\tabcolsep}{10pt}
\begin{tabular}{lccccc}
\toprule
Run & Range of $n_s$ & Reasoning effort & Successful & Time (h) & Cost (USD) \\
\midrule
Planck & $0.955$--$0.975$ & default & 19 & 2.6 & 3.4 \\
Planck-xhigh & $0.955$--$0.975$ & xhigh & 26 & 3.6 & 5.2 \\
ACT & $0.971$--$0.977$ & default & 19 & 1.6 & 3.8 \\
\bottomrule
\end{tabular}
\end{table*}

In all successful potentials, the enhancement arises where the
slope nearly vanishes as part of the potential's overall shape. In
most cases, this is a near-stationary inflection point of a
polynomial or rational function. The field reaches this region
with the velocity acquired on the plateau and decelerates. During
this phase, $\epsilon$ falls by several orders of magnitude while
the PBH scales leave the horizon. No successful potential simply
adds a bump, dip or step to a plateau at the PBH scales, as we
discouraged in the task description.

In the two Planck runs, the successful potentials fall into three
groups. The first comprises the rational quartic of
Ref.~\cite{garciabellido2017} and its variants, which have
near-stationary inflection points. The second consists of
polynomials with stationary inflection points in a bounded field
variable $x(\phi)$. When expressed in terms of $x$, the kinetic
term has a pole at the plateau, as in the $\tanh$ mapping of
$\alpha$-attractors~\cite{kallosh2013a,kallosh2013b,iacconi2021}
and the Palatini mapping of a nonminimally coupled
field~\cite{bauer2008,rasanen2018}. The third uses the quartic
$x^4[a + \ln^2(x/x_0)]$ of critical Higgs
inflation~\cite{ezquiaga2017} with these field mappings. The
agents proposed these forms from their own knowledge and adjusted
them through numerical experiments to meet the targets.

The ACT run requires a higher $n_s$, and all 19 successful
potentials contain an additional term that is negligible at the
inflection point but raises the potential at large field values,
where the CMB scales leave the horizon.

Two results lie outside the models cited above. In the pole mappings, the agent raised the order of the kinetic pole from the $\alpha$-attractor value of 2 to orders between 5 and 8. Its candidates with second-order poles gave $n_s \approx 0.94$, and its solutions with pole orders from 5 to 8 have $n_s$ between 0.957 and 0.963 (Sec.~\ref{sec:poles}). The model of this type in Ref.~\cite{wang2024} has a pole of order $8/3$ and $n_s = 0.9565$. In the ACT run, one potential produces the enhancement at a smoothed cusp, where $\eta$ stays above $-1.07$ and there is no ultra-slow-roll phase (Sec.~\ref{sec:cusp}).

\begin{figure*}[t]
\centering
\includegraphics[width=0.85\textwidth]{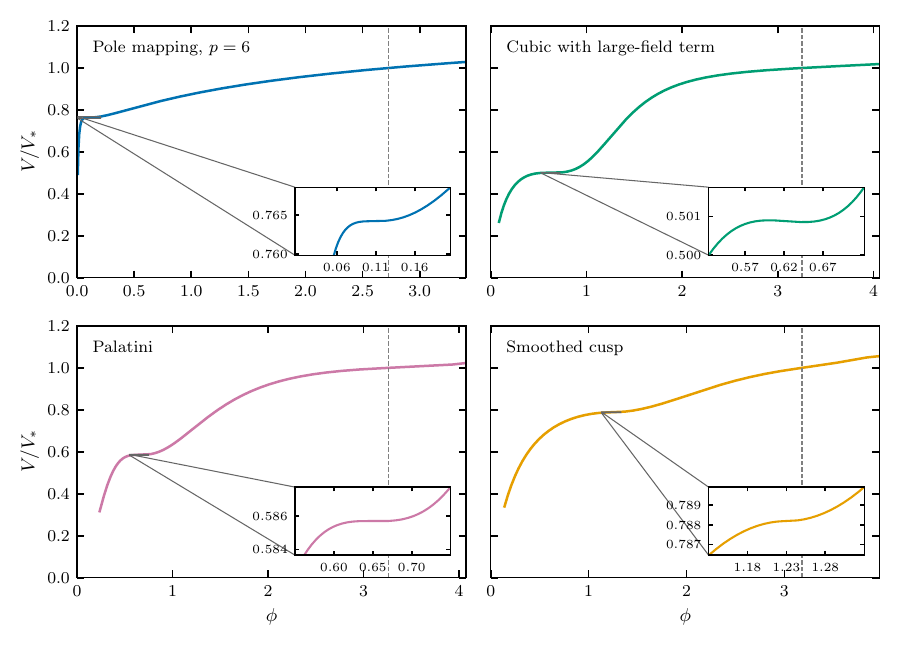}
\caption{The representative potentials of Table~\ref{tab:solutions}. The dashed line marks the field value where the pivot scale leaves the horizon, and each potential is normalized to its value $V_*$ there. The curves start at the field value where inflation ends. Each inset enlarges the nearly flat region of the potential.}
\label{fig:potentials}
\end{figure*}

\begin{figure*}[t]
\centering
\includegraphics[width=0.85\textwidth]{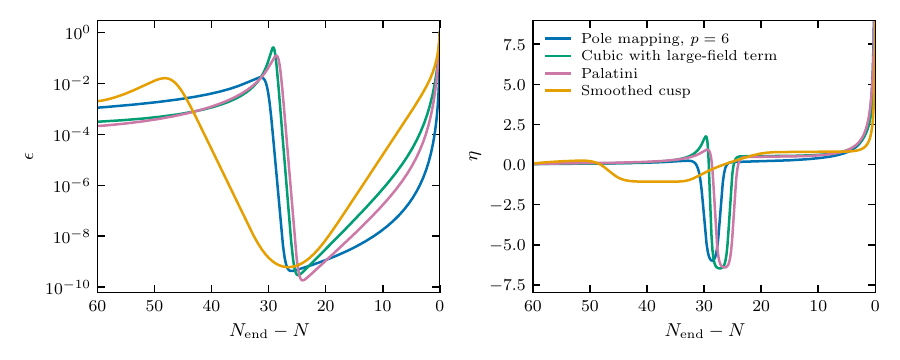}
\caption{$\epsilon$ and $\eta$ as functions of the number of e-folds before the end of inflation for the representative potentials of Table~\ref{tab:solutions}.}
\label{fig:background}
\end{figure*}

\begin{figure*}[t]
\centering
\includegraphics[width=0.85\textwidth]{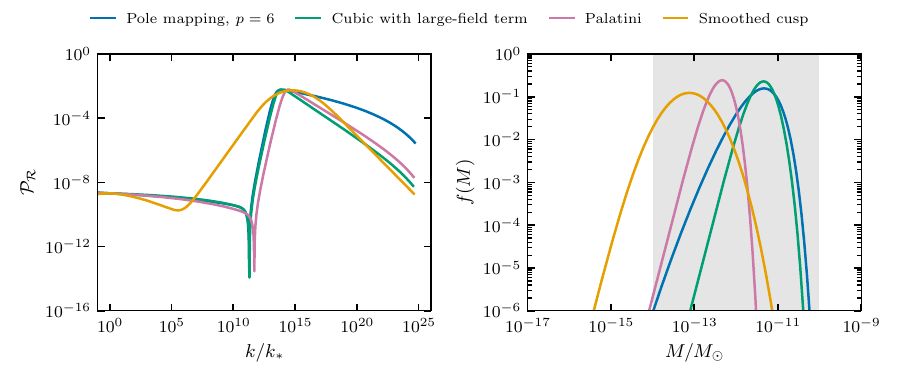}
\caption{Curvature power spectra and PBH mass functions of the representative potentials of Table~\ref{tab:solutions}. The shaded band marks the mass range of the targets.}
\label{fig:spectra}
\end{figure*}

Sections~\ref{sec:poles}--\ref{sec:cusp} describe four
representative potentials and show how the agents proposed, tested
and revised them. Table~\ref{tab:solutions} lists their
observables. Figure~\ref{fig:potentials} shows the potentials, and
Figs.~\ref{fig:background} and~\ref{fig:spectra} show the
evolution of $\epsilon$ and $\eta$, the power spectra and the mass
functions.

\begin{table*}[t]
\caption{Observables of the representative potentials of Secs.~\ref{sec:poles}--\ref{sec:cusp}: the pole mapping with $p = 6$ of Eq.~\eqref{eq:polequartic}, the cubic with a large-field term of Eq.~\eqref{eq:actrational}, the Palatini potential of Eq.~\eqref{eq:palatini} with $C_6 = 1.5\times10^{-7}$, and the smoothed cusp of Eq.~\eqref{eq:cusp}. All values are computed with the refined numerical settings of Appendix~\ref{app:task}, with $a$ calibrated to $\log_{10}F_\mathrm{in} = -0.5$. $\eta_\mathrm{min}$ is the minimum of $\eta$ between horizon exit of the pivot scale and the end of inflation.}
\label{tab:solutions}
\centering
\renewcommand{\arraystretch}{1.2}
\setlength{\tabcolsep}{9pt}
\begin{tabular}{lcccccc}
\toprule
Potential & $n_s$ & $r$ & $\mathcal{P}_\mathcal{R}^\mathrm{peak}$ & $M_\mathrm{peak}/M_\odot$ & $\log_{10}F_\mathrm{out}$ & $\eta_\mathrm{min}$ \\
\midrule
Pole mapping, $p = 6$ & 0.9593 & 0.0175 & $6.0\times10^{-3}$ & $4.7\times10^{-12}$ & $-6.5$ & $-6.0$ \\
Cubic with large-field term & 0.9745 & 0.0049 & $6.1\times10^{-3}$ & $4.6\times10^{-12}$ & $-10.0$ & $-6.5$ \\
Palatini & 0.9651 & 0.0033 & $6.1\times10^{-3}$ & $4.6\times10^{-13}$ & $-6.3$ & $-6.4$ \\
Smoothed cusp & 0.976 & 0.031 & $5.5\times10^{-3}$ & $7.6\times10^{-14}$ & $-2.1$ & $-1.07$ \\
\bottomrule
\end{tabular}
\end{table*}

\subsection{Quartic inflection point in kinetic-pole mappings}\label{sec:poles}

On one island of the Planck run, the agent began with a quartic polynomial in the $\alpha$-attractor variable $x = \tanh(\phi/S)$,
\begin{equation}
\begin{aligned}
  V &= X_0^2\left[\frac{1}{6} + y^3\left(\frac{2}{3} + \frac{y}{2}\right)\right] + 10^{-7}\,a\,x, \\
  y &= \frac{x}{X_0} - 1,
\end{aligned}
\label{eq:polequartic}
\end{equation}
where the polynomial in brackets has a stationary inflection point at $x = X_0$ and the linear term adds a small slope. In terms of $x$, the kinetic term has a pole of order $p = 2$ at the plateau $x = 1$, and $V$ approaches the plateau exponentially in $\phi$. Because the deceleration at the inflection point and the subsequent evolution take more than 20 of the last 60 e-folds, the pivot scale leaves the horizon only about 35 e-folds before the inflection point, giving $n_s \approx 0.94$. Ref.~\cite{iacconi2021} also found that for $p = 2$, PBHs compatible with the observed $n_s$ are lighter than $10^8$~g.

The agent first brought $n_s$ into the target range by adding a term that is negligible at the inflection point but raises the potential at large field values, as in all successful potentials of the ACT run (Sec.~\ref{sec:act}). It then replaced $\tanh(\phi/S)$ with the algebraic mapping
\begin{equation}
  x = \frac{z}{1+z}, \qquad z = \left(\frac{\phi}{S}\right)^{Q},
  \label{eq:polemap}
\end{equation}
which gives a kinetic pole of order $p = 2(1 + 1/Q)$ at $x = 1$, as in pole inflation~\cite{galante2014,broy2015}. With this mapping, $V$ approaches its plateau as $\phi^{-Q}$~\cite{kallosh2022}, so a higher pole order $p$ slows the approach to the plateau and gives a larger $n_s$ for the same number of e-folds. Varying the pole order from $p = 5$ to $8$ ($Q = 2/3$ to $1/3$) without a large-field correction yields solutions that meet all targets. As shown in Table~\ref{tab:poles}, $n_s$ rises with the order of the pole from $0.957$ to $0.963$. These solutions extend the $p = 8/3$ construction of Ref.~\cite{wang2024}, which gives $n_s = 0.9565$ without an additional term.

\begin{table}[t]
\caption{Successful candidates of the family of Eq.~\eqref{eq:polequartic}. The $\tanh$ row uses $X_0 = 0.5$ and adds the large-field term $Cy^{200}$ with $C = 0.015$. The other rows use the mapping of Eq.~\eqref{eq:polemap} with $X_0 = 0.65$.}
\label{tab:poles}
\centering
\renewcommand{\arraystretch}{1.2}
\setlength{\tabcolsep}{4.5pt}
\begin{tabular}{lccccc}
\toprule
Mapping & $p$ & $S$ & $n_s$ & $r$ & $M_\mathrm{peak}/M_\odot$ \\
\midrule
$\tanh$, $+\,Cy^{200}$ & 2 & 2.04 & 0.9637 & 0.0138 & $6.8\times10^{-12}$ \\
$Q = 2/3$ & 5 & 0.0622 & 0.9570 & 0.0175 & $2.8\times10^{-12}$ \\
$Q = 1/2$ & 6 & 0.0308 & 0.9593 & 0.0175 & $4.7\times10^{-12}$ \\
$Q = 0.4$ & 7 & 0.0165 & 0.9613 & 0.0159 & $7.7\times10^{-12}$ \\
$Q = 1/3$ & 8 & 0.00934 & 0.9633 & 0.0137 & $7.3\times10^{-12}$ \\
\bottomrule
\end{tabular}
\end{table}

The candidates in Table~\ref{tab:poles} all have a small slope at the inflection point, set by the calibration of $a$. In the Planck-xhigh run, an agent removed the slope term from a potential with a sixth-order pole mapping to test whether the field can cross an exactly stationary inflection point by its inertia alone:
\begin{equation}
\begin{aligned}
  V &= \left[T_0^3 + (t - T_0)^3\right]^2, \\
  t &= 1 - \left(1 + \frac{\phi}{a}\right)^{-1/2},
\end{aligned}
\label{eq:exactinflection}
\end{equation}
where $T_0 = 0.8$ is the inflection point in $t$. Because $V$ depends on $\phi$ only through $\phi/a$, the calibrated parameter $a$ is the field scale, which sets the velocity of the field as it reaches $t = T_0$ and the duration of the deceleration. At the calibrated value of $a$, the potential meets all targets, with $n_s = 0.9626$ and $r = 8.2\times10^{-4}$. Ref.~\cite{germani2017} studied the same inertial crossing in the rational quartic potential, but found the peak power insufficient for PBH dark matter even at $n_s = 0.9415$.

\subsection{Raising \texorpdfstring{$n_s$}{ns} to the ACT range}\label{sec:act}

In the ACT run, inflection-point potentials without a large-field correction gave $n_s$ between 0.955 and 0.962, below the target range. All 19 successful potentials therefore include a term that is negligible near the inflection point but raises the potential at large field values, where the CMB scales leave the horizon. The agents used an exponential, a polynomial or rational factor, or a step above the pivot field value. A representative potential is
\begin{equation}
\begin{aligned}
  V &= \frac{y(1 + Cy)}{1 + y}, \\
  y &= \left(\frac{\phi}{L} - 1\right)^3 + 1 + a\,\frac{\phi}{L},
\end{aligned}
\label{eq:actrational}
\end{equation}
with $L = 0.623$. At $a = 0$, the cubic $y$ has a stationary inflection point at $\phi = L$, and the calibrated negative value of $a$ turns it into a shallow barrier that the field crosses by its inertia (Fig.~\ref{fig:potentials}). The agent scanned $C$ in its analysis scripts and computed $n_s$ at each value, recalibrating $a$ to keep the estimated peak power fixed. At $C = 1.25\times10^{-4}$, for which $Cy \approx 0.01$ at the pivot scale, the potential meets all targets with $n_s = 0.9745$ and $r = 0.0049$. When we remove the $Cy$ term and recalibrate $a$, the same potential gives $n_s = 0.944$ and $F_\mathrm{out}$ above its limit.

The large-field correction also steepens the potential at the pivot scale, which increases the tensor-to-scalar ratio. Across the successful potentials of the ACT run, $r$ reaches 0.035, close to the upper bound of 0.036, compared with at most 0.023 in the Planck runs. Ref.~\cite{wang2026} raises $n_s$ in inflection-point models to the ACT range in the same way, by adding a second structure at large field values, but does not obtain PBH dark matter in its examples.

\subsection{A Palatini potential and its modification}\label{sec:palatini}

On one island of the Planck-xhigh run, the agent found a successful potential of the rational quartic form of Ref.~\cite{garciabellido2017}. It then attempted to obtain this shape from a scalar field $h$ with nonminimal coupling $\xi h^2 R$ in the Palatini formulation. With the Jordan-frame potential $U(h) \propto x^2(6 - 4qx + 3x^2)$, where $x = h/v$, the Einstein-frame potential is
\begin{equation}
  V = \frac{U(h)}{(1 + \xi h^2)^2}, \qquad h = \frac{\sinh(\sqrt{\xi}\,\phi)}{\sqrt{\xi}},
  \label{eq:palatini}
\end{equation}
where $\phi$ is the canonical field~\cite{rasanen2018}. The agent submitted this potential with $q = 1$, $v = 0.675$ and $\xi$ as the calibrated parameter, which meets the PBH conditions but gives $n_s = 0.937$.

The agent correctly attributed the red tilt to the field redefinition, stating in the session that ``the required canonical field transformation changes the plateau's slope.'' Since $h$ grows exponentially with $\phi$, $V$ approaches its plateau exponentially in the canonical field, lowering $n_s$ as in the $\tanh$ mapping of Sec.~\ref{sec:poles}. The agent then added a sextic term $C_6 x^6$ to $U(h)$, which changes the potential only at large field values. The agent scanned $C_6$ in its analysis scripts and found that with $C_6 = 1.5\times10^{-7}$ the potential meets all targets and gives $n_s = 0.965$. Related models with a nonminimally coupled Higgs field have been studied for PBH production in both the metric and Palatini formulations~\cite{ballesteros2017,rasanen2018}.

\subsection{Enhancement without ultra-slow roll}\label{sec:cusp}

On the island that produced the potential of Eq.~\eqref{eq:actrational}, the agent then tested whether PBH production requires ultra-slow roll. It found a potential that produces the enhancement in a constant-roll phase with $\eta \approx -1$~\cite{motohashi2015}:
\begin{equation}
\begin{aligned}
  V &= 1 - (1+y)^{-2} + \frac{E}{1 + e^{-8(\phi - 3.65)}}, \\
  y &= x\left(\sqrt{x^2 + D^2} - D\right) + \sqrt{1 + D^2} - D + a(x + 1), \\
  x &= \frac{\phi}{L} - 1,
\end{aligned}
\label{eq:cusp}
\end{equation}
with $L = 1.23$, $D = 3\times10^{-4}$ and $E = 0.0272$. Near $x = 0$, the term $x\sqrt{x^2 + D^2}$ smooths $x|x|$ over $|x| \lesssim D$. As the field crosses $x = 0$, the slope of $y$ falls linearly to $a$ and then rises linearly again, whereas at a cubic inflection point the slope vanishes quadratically. The field therefore decelerates less strongly and over a longer interval than at an inflection point. $\eta$ stays close to $-1$ for 11 e-folds and reaches a minimum of $-1.07$, compared with about $-6$ in the ultra-slow-roll phase of the other solutions (Fig.~\ref{fig:background}). In this constant-roll regime, the spectrum rises without superhorizon growth of the modes~\cite{motohashi2020}. The potential meets all targets, but the long deceleration produces a broad peak (Fig.~\ref{fig:spectra}), and $F_\mathrm{out}$ is close to its limit $F_\mathrm{in}/9$ (Table~\ref{tab:solutions}). The sigmoid term adds a step of height $E$ centered 0.5 above the pivot field value and raises $n_s$ into the ACT range. Without this term, the agent's analysis scripts gave $n_s$ below 0.92. Ref.~\cite{motohashi2020} obtained PBH dark matter in the constant-roll regime from a piecewise potential, while the potential here is a single smooth function. Ref.~\cite{autieri2025} also obtained PBH dark matter without ultra-slow roll, using potentials reconstructed from a given power spectrum in the slow-roll regime.

\section{Discussion}\label{sec:discussion}

The agents used their knowledge of inflationary models to
construct potentials that meet the joint CMB and PBH targets,
including extensions of published models. The kinetic-pole
solutions extend the constructions with orders 2 and $8/3$ in
Refs.~\cite{dalianis2019,iacconi2021,wang2024} to orders 5 to 8,
which satisfy the Planck and PBH targets without a large-field
correction. For the higher spectral tilt suggested by the ACT
target, the agents added a large-field correction and obtained PBH
dark matter, whereas a similar correction in Ref.~\cite{wang2026}
does not produce PBH dark matter. The agents also constructed a
single smooth potential with constant-roll enhancement, while
Ref.~\cite{motohashi2020} used a piecewise potential. The
resulting cusp potential, Eq.~\eqref{eq:cusp}, meets the ACT and
PBH targets without an ultra-slow-roll phase.

The agents designed and ran numerical experiments to guide the
search. For the Palatini potential, the agent connected the red
tilt to the canonical field redefinition and tested a large-field
correction before submitting the revised potential
(Sec.~\ref{sec:palatini}). The agents also tested physical
hypotheses during the search, such as constructing the cusp
potential to test whether PBH production requires ultra-slow roll.
They chose the calculations needed for the corresponding
experiments themselves. Most analysis scripts computed the
background evolution to estimate the spectral tilt and peak power,
and some also solved individual modes. These estimates guided the
revisions, while the full spectrum and mass function from formal
evaluation determined whether the revised potential met all
targets. The persistent session allowed the agent to use both its
experimental results and the evaluator's feedback in subsequent
decisions.

The PBH abundance in this work is computed with a fixed collapse
threshold and Gaussian curvature perturbations. The threshold
depends on the shape of the power
spectrum~\cite{musco2019,musco2021}, and the non-Gaussianity
generated during ultra-slow roll raises the abundance at a given
amplitude~\cite{biagetti2021,taoso2021,caravano2025}. Changing the threshold or
the statistics therefore changes the peak amplitude required for
the target abundance, and the parameter $a$ of each potential must
be recalibrated. In Appendix~\ref{app:threshold}, we recalibrate
the four representative potentials at a lower and a higher
threshold. For the three inflection-point potentials, the
recalibration leaves $n_s$ and $r$ almost unchanged. Two of them
still meet all targets at both thresholds, and for the pole
mapping with $p = 6$ the recalibrated $a$ moves the peak out of
the mass window. For the smoothed cusp, $n_s$ depends strongly on
$a$, and the recalibration moves $n_s$ out of the ACT range. The
CMB predictions of the inflection-point potentials are therefore
insensitive to the collapse threshold, and only their mass
functions need to be rechecked, while the cusp potential must be
retuned as a whole.

The enhanced curvature perturbations that generate the PBHs also
induce a stochastic gravitational-wave background at second
order~\cite{ananda2007,baumann2007,kohri2018}. For PBHs in the
asteroid mass range, this background peaks at millihertz
frequencies, within the sensitivity band of the Laser
Interferometer Space Antenna (LISA)~\cite{cai2019,bartolo2019}. A natural
extension is to include the induced gravitational-wave spectrum in
the evaluation and use it as an additional target in the search.
More broadly, our work demonstrates how LLM agents can contribute
to cosmological model building by combining physical knowledge
with numerical experiments.

\begin{acknowledgments}
G.~Y. acknowledges support by the Fundamental Research Funds for the Central Universities under Grant No.~E6EQ0202X2. J.~Z. is supported by the National Natural Science Foundation of China (NSFC) under Grants No.~E414660101 and No.~12547104, and by the Fundamental Research Funds for the Central Universities under Grants No.~E4EQ6604X2 and No.~E3ER6601A2. Y.-S.~P. is supported by the National Key Research and Development Program of China under Grant No.~2021YFC2203004 and by the NSFC under Grant No.~12475064.
\end{acknowledgments}

\appendix

\section{Task setup}\label{app:task}

We release the files of the three runs on Zenodo~\cite{zenodo2026}. For each run, the files contain the configuration with the full task description, the evaluator and its solver, the initial program, the archive of all committed programs with their metrics, and the sessions of the agents.

\begin{table*}[t]
\caption{Numerical settings used during the search and for the values reported in Sec.~\ref{sec:results}. The derivative of $V$ is a fourth-order central difference with a step relative to $\max(1, |\phi|)$. The absolute tolerances are $10^{-2}$ and $10^{-3}$ times the relative tolerances of the background and mode integrations, respectively. The spacing in $\ln k$ is also the step of the finite difference that gives $n_s$.}
\label{tab:numerics}
\centering
\renewcommand{\arraystretch}{1.2}
\setlength{\tabcolsep}{12pt}
\begin{tabular}{lcc}
\toprule
Setting & Search & Refined \\
\midrule
Step of the derivative of $V$ & $10^{-4}$ & $2\times10^{-5}$ \\
Relative tolerance of the background integration & $10^{-11}$ & $10^{-13}$ \\
Relative tolerance of the mode integration & $10^{-9}$ & $10^{-9}$ \\
$k/(aH)$ at which the modes are initialized & 100 & 300 \\
Spacing in $\ln k$ of the power spectrum & 0.05 & 0.025 \\
Spacing in $\ln M$ of the mass function & 0.05 & 0.0125 \\
\bottomrule
\end{tabular}
\end{table*}

\begin{table*}[t]
\caption{The representative potentials of Table~\ref{tab:solutions} recalibrated with the compaction threshold $C_c$ lowered and raised. The rows with $C_c = 0.55$ repeat Table~\ref{tab:solutions}. For the Palatini potential, $a$ is $\xi$. Where the target abundance lies outside the interval of $a$ specified by the candidate, the interval was widened.}
\label{tab:threshold}
\centering
\renewcommand{\arraystretch}{1.15}
\setlength{\tabcolsep}{8pt}
\begin{tabular}{lccccccc}
\toprule
$C_c$ & $a$ & $\log_{10}F_\mathrm{in}$ & $\log_{10}F_\mathrm{out}$ & $n_s$ & $r$ & $\mathcal{P}_\mathcal{R}^\mathrm{peak}$ & $M_\mathrm{peak}/M_\odot$ \\
\midrule
\multicolumn{8}{l}{Pole mapping, $p = 6$} \\
0.45 & $-2.22\times10^{-7}$ & $-0.51$ & $-1.04$ & 0.9625 & 0.0158 & $3.1\times10^{-3}$ & $2.1\times10^{-14}$ \\
0.55 & $-4.07\times10^{-8}$ & $-0.51$ & $-6.5$ & 0.9593 & 0.0175 & $6.0\times10^{-3}$ & $4.7\times10^{-12}$ \\
0.60 & $5.07\times10^{-8}$ & $-0.51$ & $-0.25$ & 0.9568 & 0.0187 & $9.1\times10^{-3}$ & $1.6\times10^{-10}$ \\
\addlinespace[3pt]
\multicolumn{8}{l}{Cubic with large-field term} \\
0.45 & $-3.8790\times10^{-3}$ & $-0.51$ & $-6.1$ & 0.9767 & 0.0048 & $3.3\times10^{-3}$ & $4.2\times10^{-13}$ \\
0.55 & $-3.8834\times10^{-3}$ & $-0.51$ & $-10.0$ & 0.9745 & 0.0049 & $6.1\times10^{-3}$ & $4.6\times10^{-12}$ \\
0.60 & $-3.8854\times10^{-3}$ & $-0.51$ & $-4.5$ & 0.9732 & 0.0050 & $8.8\times10^{-3}$ & $1.8\times10^{-11}$ \\
\addlinespace[3pt]
\multicolumn{8}{l}{Palatini} \\
0.45 & $1.435924$ & $-0.51$ & $-2.2$ & 0.9699 & 0.0032 & $3.3\times10^{-3}$ & $3.6\times10^{-14}$ \\
0.55 & $1.435926$ & $-0.51$ & $-6.3$ & 0.9651 & 0.0033 & $6.1\times10^{-3}$ & $4.6\times10^{-13}$ \\
0.60 & $1.435927$ & $-0.51$ & $-8.6$ & 0.9623 & 0.0034 & $8.7\times10^{-3}$ & $2.0\times10^{-12}$ \\
\addlinespace[3pt]
\multicolumn{8}{l}{Smoothed cusp} \\
0.45 & $2.23\times10^{-4}$ & $-0.51$ & $3.8$ & 1.090 & 0.065 & $3.9\times10^{-3}$ & $4.0\times10^{-16}$ \\
0.55 & $1.285\times10^{-4}$ & $-0.51$ & $-2.1$ & 0.976 & 0.031 & $5.5\times10^{-3}$ & $7.6\times10^{-14}$ \\
0.60 & $1.12\times10^{-4}$ & $-0.51$ & $-3.6$ & 0.907 & 0.033 & $7.8\times10^{-3}$ & $3.3\times10^{-13}$ \\
\bottomrule
\end{tabular}
\end{table*}

The task description presents the search as a study of which properties of a potential can raise $\mathcal{P}_\mathcal{R}$ from CMB scales to PBH scales, and it gives the guidance on the form of the potential described in Sec.~\ref{sec:setup}. It asks the agent to test one idea with each commit and to state the idea, the background dynamics that produce the rise, the role of each parameter and what the result shows. A candidate that misses the targets counts as a useful result when the cause is identified. For a potential motivated by a physical theory, the agent states which parameters the theory fixes and which are free.

A candidate program defines $V(\phi; a)$, the interval of $a$ for the calibration and the initial field value $\phi_0$. The task description specifies the evaluation and calibration of Secs.~\ref{sec:evaluation} and~\ref{sec:calibration}. The evaluator accepts a value of $a$ when $V$ stays positive, inflation lasts at least 68 e-folds after $\phi_0$, the field does not turn around, and the slow-roll estimate of the peak power, $A_s (H^2/\epsilon)_\mathrm{max}/(H^2/\epsilon)_*$, is below 1. The last condition avoids very slow integrations of the modes. Both ends of the interval must be accepted. The evaluator then finds the calibrated value of $a$ by bisection with spectra on a grid of step 0.2 in $\ln k$ and computes the final spectrum at the interpolated value.

After each commit, the agent receives whether the candidate meets the targets, the fitness described in Sec.~\ref{sec:setup}, the observables of Eq.~\eqref{eq:targets}, and diagnostics of the background and the spectrum. The diagnostics include the calibrated value of $a$, the height and position of the peak of $\mathcal{P}_\mathcal{R}$, the peak mass of $f(M)$, and the two features of the MAP-Elites grid.

Table~\ref{tab:numerics} lists the numerical settings used during the search and the refined settings used for the values reported in Sec.~\ref{sec:results}. We keep the tolerance of the mode integration at its search value, because a tolerance of $10^{-11}$ changes $n_s$ by less than $10^{-4}$ and makes the evaluation about 100 times slower.

With the refined settings, we recalibrate $a$ for each reported potential. For all of them except the smoothed cusp, the calibrated value of $a$ changes by less than 0.1\%, $n_s$ by less than $3\times10^{-4}$, $r$ by less than 0.1\%, $\log_{10}F_\mathrm{out}$ by at most 0.04 and $M_\mathrm{peak}$ by less than 3\%. The smoothed cusp of Eq.~\eqref{eq:cusp} is more sensitive to the step of the derivative of $V$, because its cusp is smoothed over a field range of about $4\times10^{-4}$, only three times the step used during the search. At the value of $a$ found in the search, the refined step raises $F_\mathrm{in}$ by a factor of 2.3. The recalibration changes $a$ by 1\% and raises $n_s$ from 0.972 to 0.976, which remains within the ACT range.

\section{Dependence on the collapse threshold}\label{app:threshold}

We repeat the evaluation of the representative potentials of Table~\ref{tab:solutions} with the compaction threshold lowered to $C_c = 0.45$ and raised to $C_c = 0.60$, which correspond to $g_c = 0.573$ and $0.912$ in Eq.~\eqref{eq:critical}. The numerical settings are those of Table~\ref{tab:solutions}, and $a$ is recalibrated to $\log_{10}F_\mathrm{in} = -0.5$ within the interval specified by the candidate. At fixed $a$, a change of $0.1$ in $C_c$ changes $F_\mathrm{in}$ by several orders of magnitude, and the calibrated peak amplitude changes by a factor between 1.4 and 2. In five cases the target abundance lies outside the interval of $a$ specified by the candidate, and we widened the interval until the target was bracketed. Table~\ref{tab:threshold} lists the results. The cubic and the Palatini potential meet all targets at both thresholds. The pole mapping fails the condition on $F_\mathrm{out}$ at both thresholds, because the recalibrated $a$ moves the peak out of the mass window. The smoothed cusp fails the range of $n_s$ at both thresholds.

\bibliography{references}

\end{document}